\documentclass[pra,aps,twocolumn,longbibliography, nofootinbib, showpacs, 10pt]{revtex4-2}

\usepackage{amsmath, graphicx, color, times, amssymb,xcolor}
\usepackage[colorlinks=true,citecolor=blue,linkcolor=blue,urlcolor=blue]{hyperref}
\usepackage{url}

\begin{document}

\title{Partial Accessibility and Nonlocal Magic in Long-Range Spin Systems}
\author{Arkaprava Sil$^{1}$, Rahul Chauhan$^{2}$, Prasant Mallik$^{1}$, Ayan Sahoo$^{2}$, Anindita Bera$^{3}$, Debraj Rakshit$^{2}$, Sudipto Singha Roy$^{1}$}
\affiliation{$^1$Department of Physics, Indian Institute of Technology (Indian School of Mines), Dhanbad 826004, India} 
\affiliation{$^2$ Harish-Chandra Research Institute, Homi Bhabha National Institute, Chhatnag Road, Jhunsi, Prayagraj 211019, India} 
\affiliation{$^3$Department of Mathematics, Birla Institute of Technology Mesra, Ranchi 835215, India}

\begin{abstract}

Long-range interacting quantum systems provide a setting in which each spin can interact with many other spins across the system, leading to a nontrivial spatial distribution of quantum correlations and resources. Understanding these properties from measurements on the complete many-body state can be challenging, particularly for large systems. This motivates the question of whether partial access to a quantum state, through measurements on a small number of spins, can nevertheless provide useful information about its global properties. Here, we investigate this question in a one-dimensional long-range spin-$1/2$ XXZ model, focusing on quantum magic, or nonstabilizerness, and its relation to entanglement. We show that the stabilizer R\'enyi entropy (SRE) of a nearest-neighbor two-qubit reduced state retains characteristic features of the full-system SRE across different quantum phases. For more distant spin pairs, pairwise SRE can remain appreciable even when concurrence is strongly suppressed. We further find that SRE and concurrence respond differently to missing couplings, and their spatial patterns together provide information about the interaction network. We then study nonlocal magic across bipartitions using the nonlocal min-relative entropy. Unlike entanglement entropy, nonlocal magic exhibits a stronger dependence on the choice of bipartition, particularly in the XY and continuous-symmetry-breaking phases. Finally, following global quantum quenches, we find that entanglement can increase even when the SRE of a reduced subsystem decreases. Our results demonstrate the complementary information provided by entanglement and nonstabilizerness and the usefulness of partial access to many-body quantum states.

\end{abstract}

\maketitle

\section{Introduction} 

Over the past few decades, quantum many-body systems have emerged as potential platforms for exploring and implementing ideas from quantum information theory~\cite{Lewenstein_2007,Amico_2008,Bloch_2008,Eisert_Plenio_2010,Georgescu_2014,DeChiara_2018}. The interplay between quantum information and many-body physics has provided new ways to understand collective behaviour and study the properties of interacting quantum systems~\cite{Wu_Sarandy_Lidar_2004,Osterloh_2002,Osborne_Nielsen_2002,Vidal_2003,Amico_2008,Laflorencie_2016,DeChiara_2018}, as well as to investigate the resources that can be harnessed for quantum information processing~\cite{Nielsen_Chuang_2000,Raussendorf_2001,Henderson_2001,Horodecki_2009,Bera_2017,Frerot_2023}. Among these resources, entanglement has received particular attention. It has become an important tool for characterizing quantum correlations~\cite{DeChiara_2018,Frerot_2023}, investigating quantum phase transitions~\cite{Horodecki_2009,Osterloh_2002,Amico_2008}, exploring topological order~\cite{Levin_2006,Kitaev_2006}, and developing efficient numerical methods such as tensor-network approaches~\cite{White_1993,Verstraete_2008,Eisert_2010,Schollwock_2011,Orus_2019,Cirac_2021}. However, entanglement alone does not fully characterize the resources available in a quantum state. The Gottesman--Knill theorem~\cite{Aaronson_Gottesman_2004} provides a clear example: quantum circuits composed entirely of Clifford gates can generate highly entangled states while remaining efficiently classically simulable, provided the initial states and measurements belong to the stabilizer framework. This distinction has motivated the study of {\it quantum magic}, or nonstabilizerness, which quantifies the resources that take a quantum state beyond the stabilizer framework~\cite{Veitch_2014,Howard_2014}.

Although quantum magic has a clear significance as a resource beyond the stabilizer framework, its quantification in many-body systems remains a challenging problem~\cite{Howard_2014,Veitch_2014,Howard_2017,Liu_2022}.  The stabilizer Rényi entropy (SRE) provides a useful measure of nonstabilizerness and has been employed to investigate its properties in interacting quantum systems~\cite{Leone_2022}. In particular, recent studies have explored the generation and dynamics of magic in different many-body settings~\cite{Oliviero_2022, Haug_2023,Rattacaso_2023,Odavic_2023,Tarabunga_2024, Russomanno2025,Turkeshi_2025,Chaki_2026}. An important question in this context is how nonstabilizerness is distributed across a many-body system and whether it can be characterized when access to the complete quantum state is restricted. Most studies of SRE consider the full many-body state. However, in an experiment, complete access to a large quantum system may be difficult, whereas measurements on a small subsystem can be more accessible. This raises the question of whether the reduced state of a few spins can retain information about the nonstabilizerness of the full system~\cite{Sarkar_2026}. The mixed-state SRE provides a natural framework for addressing this question. By examining the SRE of reduced density matrices, one can investigate whether the quantum many-body phase-dependent features of nonstabilizerness remain visible even when only a small part of the system is considered.

However, local accessibility does not by itself reveal how nonstabilizerness is encoded in correlations between different parts of a system. This motivates a complementary question: {\it how much magic is associated with correlations across a bipartition, rather than with the individual subsystems}? Nonlocal magic~\cite{Sierant_2026, Hamma_2026, Aditya_2026, Aditya_2026_2, Heera_2026, Giampaolo_2026, Ebner_2026, Jha_2026} addresses this question by quantifying the nonstabilizerness that cannot be removed through local unitary transformations acting separately on the two subsystems. Its quantification generally involves an optimization over local unitaries, which can be difficult to evaluate. Recently, in Ref.~\cite{Sierant_2026} (see also~\cite{Hamma_2026}) an exact expression for the nonlocal magic based on stabilizer fidelity, has been derived that shows the optimization can be reduced to a finite maximization involving the Schmidt coefficients of the state. This result provides a convenient way to examine how nonlocal magic is distributed across different bipartitions of a many-body system. Comparing this distribution with the corresponding entanglement entropy allows us to investigate whether nonlocal magic follows the same structure as bipartite entanglement or reveals additional features of the many-body state.

To investigate these aspects of quantum magic, in this work, we consider a one-dimensional long-range spin-$1/2$ XXZ model, in which the range of interactions and the relative strengths of the spin couplings can be varied independently~\cite{Maghrebi_2017}. This model supports distinct quantum phases, including ferromagnetic Ising, XY, continuous-symmetry-breaking (CSB), and antiferromagnetic Ising phases~\cite{Gong_2016,Maghrebi_2017}. Quantum correlations and entanglement in long-range spin chains have been studied from several perspectives, including ground-state correlations, entanglement entropy, and fidelity susceptibility~\cite{Ren_2020}, as well as entanglement spectra and geometric entanglement~\cite{Schneider_2022}. The effects of long-range interactions on continuous symmetry breaking and bipartite entanglement scaling have also been investigated~\cite{Li_2021}. Furthermore, genuine multipartite entanglement, quantified through the generalized geometric measure, has been explored in ground and quenched states of variable-range Heisenberg chains~\cite{RoyDhar_2019}. Motivated by these studies, we investigate quantum magic in this model, focusing on its signatures in reduced subsystems and its distribution across bipartitions, and compare these features with the corresponding entanglement properties.

Our analysis begins by using the full-system SRE to characterize the ground-state phase diagram and examining how the resulting phase structure compares with that revealed by entanglement entropy. We then show that the SRE of a nearest-neighbor two-qubit reduced state retains the main phase-dependent features of the full-system result, indicating that signatures of nonstabilizerness remain accessible even when measurements are restricted to a small subsystem. Extending this analysis to all pairs of spins, we find that pairwise SRE can remain appreciable over distances where entanglement as quantified by concurrence~\cite{Wootters_2001} is strongly suppressed. We further examine how pairwise SRE and concurrence respond to defects in the interaction network, revealing distinct signatures of broken couplings.

The second part of our analysis focuses on the generation and distribution of nonlocal magic in the system, quantified through the nonlocal min-relative entropy (NMRE)~\cite{Sierant_2026} across different bipartitions. We find that the overall behaviour of NMRE remains broadly similar to that of conventional magic and captures the characteristic features of the different quantum phases. However, a closer examination reveals a much richer dependence on the choice of bipartition. In particular, unlike the relatively smooth variation of entanglement entropy, the NMRE exhibits pronounced fluctuations, especially in the XY phase. This indicates that the distribution of nonlocal magic is sensitive not only to the phase of the system but also to how the system is partitioned. Thus, NMRE provides additional information about the structure of quantum correlations that is not readily captured by entanglement entropy alone.

Finally, we investigate the dynamics of magic and entanglement following quantum quenches into different parameter regimes. We find that their evolution depends strongly on both the initial state and the post-quench Hamiltonian. Notably, an increase in entanglement entropy does not necessarily lead to an increase in stabilizer Rényi entropy (SRE); the two quantities can even exhibit opposite responses to the same quench. This highlights an important distinction between entanglement and nonstabilizerness as resources: although they may develop simultaneously, their generation is governed by different aspects of quantum dynamics. Our results therefore establish that entanglement growth alone is insufficient to characterize the generation of quantum magic and emphasize the need to treat these two resources as complementary, rather than interchangeable, indicators of many-body quantum correlations.

The paper is organized as follows. Sec.~\ref{model} introduces the long-range XXZ model and describes its ground-state phase diagram. In Sec.~\ref{measures}, we introduce the measures of entanglement and nonstabilizerness used in this work, including the stabilizer Rényi entropy and the nonlocal min-relative entropy. Secs.~\ref{results0}-~\ref{results2} presents our main results on the ground-state properties, partial accessibility of nonstabilizerness, and nonlocal magic. We then turn to the nonequilibrium dynamics in Sec.~\ref{quench}, where we investigate the changes in SRE and entanglement entropy following global quenches to different parameter regimes. Finally, Sec.~\ref{conclusion} summarizes our findings and presents the conclusions.

\section{Model}
\label{model}
Before discussing our findings in detail, we first introduce the model Hamiltonian considered in this work, defined on a  one-dimensional (1D) lattice of $L$ sites, given by 
{ \small
\begin{eqnarray}
 H_{\text{LR-XXZ}} = \sum_{i=1}^{L-1} \sum_{\substack{j=2 \\ j>i}}^L \left[ \frac{J_1}{|i-j|^{\alpha}} (\sigma^x_i \sigma^x_{j} + \sigma^y_i \sigma^y_j) + \frac{J_2}{|i-j|^{\alpha}} \sigma^z_i \sigma^z_j \right].
\end{eqnarray}
} 
\noindent Here, $\sigma_i^k$, with $k\in\{x,y,z\}$, denotes the Pauli operator acting on site $i$. The parameters $J_1$ and $J_2$ represent the coupling strengths of the $XY$- and $ZZ$-interactions, respectively, while $\alpha$ controls the spatial decay of the long-range interactions. Additionally, we consider open boundary conditions throughout and fix $J_1=-1$. To explore the different phases of the model, we vary $J_2$ and $\alpha$ and investigate various properties of the Hamiltonian. In particular, we consider three regimes: (i) the short-range limit, $\alpha\gg 1$ (however, in our case $\alpha \approx 4$ already mimics this), where the interactions are dominated by nearest-neighbor couplings; (ii) the intermediate regime, $0<\alpha<1$, where long-range interactions remain significant; and (iii) the uniform-coupling limit, $\alpha=0$, where the interaction strength is independent of distance. 

The long-range XXZ model is relevant to current quantum-simulation efforts, as spin-spin interactions with tunable spatial ranges can be engineered in trapped-ion and ultracold-atom platforms~\cite{Chu_2020}. In particular, a scheme for realizing the long-range spin-$1/2$ XXZ Hamiltonian in a trapped-ion simulator has been proposed, providing a route to studying its nonequilibrium dynamics~\cite{Macri_2021}. More recently, variational quantum algorithms have also been used to investigate the ground-state properties and phase transitions of this model~\cite{Dev_2026}. Below, we summarize the different quantum phases of the model, which are relevant to our subsequent analysis.

\subsection*{Ground state phase properties}

The ground-state phase diagram of the long-range XXZ model has been studied using bosonization, renormalization-group theory, spin-wave analysis, and density-matrix renormalization-group calculations~\cite{Maghrebi_2017}. The model has a $U(1)$ symmetry corresponding to rotations in the $x$--$y$ plane and exhibits four phases in the $(J_2,\alpha)$ plane:

(i) \textit{Ferromagnetic (FM) Ising phase:} For $J_2<-1$, the spins are polarized along the $z$ direction, and the phase is gapped. The transition from the FM phase to the XY or continuous-symmetry-breaking (CSB) phase is first order.

(ii) \textit{XY phase (Tomonaga--Luttinger liquid):} This phase is gapless and described by a conformal field theory with central charge $c=1$. Transverse spin correlations decay algebraically, indicating the absence of long-range order in the $x$--$y$ plane.

(iii) \textit{Continuous-symmetry-breaking phase:} For sufficiently slow decaying interactions, the long-range interaction produces long-range order in the $x$--$y$ plane. The transverse spin correlations approach a nonzero constant at large distances. The phase remains gapless, but conformal symmetry is broken by the long-range interaction.

(iv) \textit{Antiferromagnetic (AFM) Ising phase:} For sufficiently large positive $J_2$, the system develops antiferromagnetic order along the $z$ direction. The phase is gapped, and its boundary depends on $\alpha$.

\section{Measures: Entanglement and Nonstabilizerness}
\label{measures}
Having introduced the model Hamiltonian and quantum phases it exhibits, we now turn to the diagnostics used to characterize its static and dynamical properties.
\subsection{Entanglement}

One of the supportive diagnostics we use in our study is the bipartite entanglement of the ground state of the model. To quantify the entanglement between two halves, $A$ and $B$, of a pure state $\rho = |\psi\rangle\langle\psi|$, we use the von Neumann entanglement entropy, which is given by
\begin{align}
 S = - \text{Tr}\left[\rho_A \log_2 \rho_A \right],
\end{align}
\noindent where $\rho_A = \text{Tr}_B(\rho)$ is the reduced state of $A$. However, when we want to know the entanglement content solely of the reduced state $\rho_A$, the entanglement entropy is not a suitable measure, since $\rho_A$ is, in general, a mixed state. In such a case, when the subsystem $A$ consists of two qubits, the concurrence provides a measure of entanglement. It is given by
\begin{align}
 \mathcal{C}(\rho) = \max(0, \lambda_1-\lambda_2-\lambda_3-\lambda_4),
\end{align}
where $\lambda_1\geq\lambda_2\geq\lambda_3\geq\lambda_4$ are the eigenvalues of the matrix
$\sqrt{\sqrt{\rho}\tilde{\rho}\sqrt{\rho}}$, with 
$\tilde{\rho}=(\sigma^y \otimes \sigma^y ) \rho^* (\sigma^y \otimes \sigma^y)$.

\subsection{Nonstabilizerness}

We next define one of the crucial diagnostics used in our work, namely, the second-order Stabilizer Rényi Entropy (SRE), which quantifies nonstabilizerness or magic. For a pure state $|\psi\rangle$, it is given by
\begin{align}
 \mathcal{M}_2(|\psi\rangle) = -\log_2\left[\frac{1}{2^L} \sum_{P\in \mathcal{P}_L} |\langle\psi|P|\psi\rangle|^4 \right].
 \label{eqn:pure_SRE}
\end{align}
\noindent Here, $\mathcal{P}_L$ denotes the set of $4^L$ Pauli strings made from $I$, $\sigma^x$, $\sigma^y$, and $\sigma^z$. However, for a generic mixed state $\rho$, the expression for SRE gets a correction term and is given by
\begin{align}
 \mathcal{M}_2(\rho) = -\log_2\left[\frac{1}{2^L} \sum_{P\in \mathcal{P}_L} |\text{Tr}(\rho P)|^4 \right]
 + \log_2\left[\text{Tr}(\rho^2)\right].
\label{eqn:mixed_SRE}
\end{align}

For a pure state, the second term becomes zero, and Eq.~(\ref{eqn:mixed_SRE}) reduces to Eq.~(\ref{eqn:pure_SRE}).  It should be noted that this quantity is invariant under Clifford operations and additive~\cite{Leone_2022}. However, we note that its general monotonicity under stabilizer operations has not been established; numerical evidence suggests its nonincreasing behavior under partial trace. Consequently, we use it as a diagnostic of nonstabilizerness rather than claiming general resource-theoretic monotonicity.

The conventional SRE provides a useful measure of nonstabilizerness, but its exact computation becomes difficult for large systems as it involves a sum over all Pauli strings. 
In recent years, Monte Carlo methods based on Pauli sampling~\cite{Tarabunga_2023_PauliMarkov,Lami_Collura_2023,Tarabunga_Castelnovo_2024} have been developed to address this problem. These methods estimate the SRE by sampling a subset of Pauli strings and can be combined with matrix-product-state representations to obtain estimates of magic, with statistical errors controlled by the number of samples. In our case,  we compute the SRE exactly following Eqs.~(\ref{eqn:pure_SRE}) and (\ref{eqn:mixed_SRE}). Importantly, full quantum state tomography is often impractical for large quantum systems, whereas partial access to the density matrix may still provide useful information about their dominant states and physical properties. In this context, the mixed-state definition of SRE offers a useful framework for characterizing nonstabilizerness with limited resources, without requiring complete access to the quantum state and serves instrumental for our analysis. 

\subsection{Nonlocal nonstabilizerness}

One of the main diagnostics for our second objective is the quantification of nonlocal nonstabilizerness in the system. It measures the component of magic that cannot be removed by local unitary transformations. For a bipartite system $A\cup B$, the nonlocal SRE is defined as
\begin{align}
\mathcal{M}_2^{\mathrm{NL}}(|\psi\rangle)
=
\min_{U_A,U_B}
\mathcal{M}_2\left[(U_A\otimes U_B)|\psi\rangle\right],
\label{eqn:nonlocal_SRE}
\end{align}
where $U_A$ and $U_B$ are arbitrary local unitaries acting on subsystems $A$ and $B$, respectively. 
The optimization in Eq.~(\ref{eqn:nonlocal_SRE}) is computationally demanding. To address this difficulty, recent studies have explored effective bounds based on the entanglement spectrum. In particular, Schmidt-basis constructions provide upper bounds on nonlocal SRE, while spectral approaches relate it to entanglement entropy and the anti-flatness of the entanglement spectrum~\cite{Cao_Cheng_2025,Torre_Franchini_2026,Liu_Cui_2026}. These approaches avoid direct optimization over arbitrary local unitaries and highlight the role of the entanglement spectrum in characterizing nonlocal magic.

In this work, in order to compute nonlocal magic, we instead use  fidelity-based definition of nonstabilizerness. For an $N$-qubit pure state $|\psi\rangle$, the stabilizer fidelity is defined as
\begin{align}
F_{\mathrm{STAB}}(|\psi\rangle)
=
\max_{|\phi\rangle\in\mathrm{STAB}_N}
|\langle\phi|\psi\rangle|^2,
\end{align}
where $\mathrm{STAB}_N$ denotes the set of all $N$-qubit stabilizer states. The corresponding min-relative entropy (MRE) is
\begin{align}
D_{\min}(|\psi\rangle)
=
-\log_2\left[F_{\mathrm{STAB}}(|\psi\rangle)\right].
\end{align}
The MRE vanishes for stabilizer states and quantifies the deviation of a pure state from the stabilizer set.

\begin{figure*}
\centering
 \includegraphics[width=0.75\linewidth]{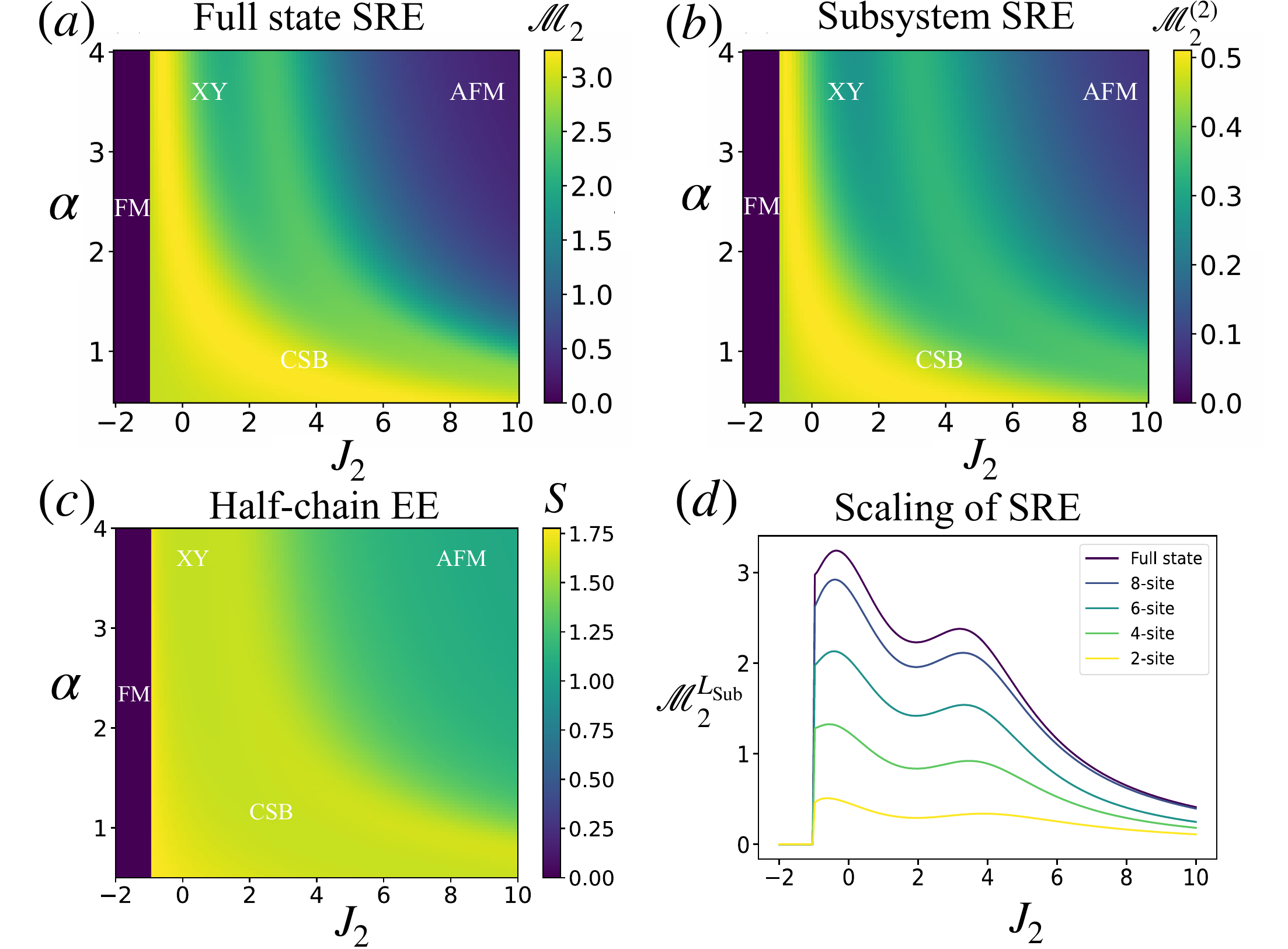} 
\caption{{\bf Ground-state SRE for full and reduced states and bipartite entanglement computed for the half chain of the long-range XXZ model in the $(\alpha,J_2)$ plane for $L=10$}. (a) SRE of the full ground state ($\mathcal{M}_2$). (b) SRE of the reduced state ($\mathcal{M}_2^{(2)}$) of the first two qubits. The two quantities exhibit similar qualitative features across the parameter plane. We compare the behavior with half-chain entanglement entropy as shown in (c). Additionally, a scaling of reduced SRE with subsystem size ($L_{\mathrm{Sub}}$) is also shown in (d), for $L_{\mathrm{Sub}}=2, 4, 6, 8$ and $J_1=-1$, $\alpha=2.5$.} 
 \label{fig:SRE_static_phase_diagram}
\end{figure*}

If we divide our system into two parts, $A$ and $B$, with system sizes $N_A$ and $N_B$, respectively, and assume $N_A\leq N_B$, we can perform arbitrary unitary operations $U_A$ and $U_B$ separately on $A$ and $B$ to decrease the magic of the state. After optimizing over $U_A$ and $U_B$ to minimize the magic, the remaining magic can be regarded as the nonlocal magic shared between $A$ and $B$. Taking MRE as the measure of magic, the nonlocal min-relative entropy (NMRE) is given by
\begin{align}
 D_{\text{min}}^{\text{NL}}(|\psi\rangle)
 =-\log_2\left[
\max_{U_A,U_B}
F_{\text{STAB}}\left((U_A\otimes U_B)|\psi\rangle\right)
\right].
\end{align}

Similar to the definition presented in Eq.~(\ref{eqn:nonlocal_SRE}), calculation of this quantity is extremely challenging. In addition to the optimization over $U_A$ and $U_B$, calculating the stabilizer fidelity itself requires a search over all stabilizer states, whose number scales as $2^{\mathcal{O}(N^2)}$. However, a recent article~\cite{Sierant_2026},  explicitly shows that the NMRE can be calculated exactly and efficiently using the entanglement spectrum. It can be shown that $D_{\text{min}}^{\text{NL}}$ can be written as
\begin{align}
D_{\text{min}}^{\text{NL}}(|\psi\rangle)
=-\log_2\left[
\max_{0\leq k\leq N_A}
 \frac{1}{2^k}
\left(\sum_{i=0}^{2^k-1}\mu_i\right)^2
\right],
\end{align}
\noindent where $\mu_i$ are the Schmidt coefficients of $|\psi\rangle$ across the bipartition $A$ and $B$.

\section{Main Results}
\label{results}
With this background, we now present our main results  on the characterization of quantum properties in the long-range XXZ model. Let us remind the reader that our study has two main objectives. First, we investigate whether nonstabilizerness, quantified by the stabilizer R\'enyi entropy (SRE), can distinguish the different phases of the model. In this regard, our primary focus is on whether the SRE of a reduced subsystem retains the phase-dependent features of the full ground state, thereby assessing its usefulness as a probe of quantum phases when only partial access to the system is available. We further investigate how the SRE and entanglement entropy evolve following quantum quenches induced by Hamiltonians corresponding to different phases. 
Second, we characterize nonlocal magic in the ground state using the nonlocal min-relative entropy. Together, these studies explore nonstabilizerness both as a probe of ground-state phases and as a measure of quantum resource generation under global quenches. 

\subsection{Comparison of full and subsystem SRE}
\label{results0}

We begin by presenting the SRE of the full ground state and the reduced state of the first two qubits for $L=10$, and comparing their behaviour with the phase diagram reported in Ref.~\cite{Maghrebi_2017}. Figure~\ref{fig:SRE_static_phase_diagram}(a) shows that the SRE varies systematically across the $(\alpha,J_2)$ plane. In the ferromagnetic (FM) phase, $J_2<-1$, the SRE vanishes for all $\alpha$, as expected for a spin-polarized ground state, which is a stabilizer state. At $J_2=-1$ the SRE rises rapidly from zero to a high value, $\mathcal M_2\approx3.20$ for the full state. For slightly larger values of $J_2$, the SRE remains high along the left edge of the plane and at small $\alpha$, corresponding to the CSB region. In the XY phase (large $\alpha$, moderate $J_2$) it takes
intermediate values, $\mathcal M_2\approx2.00$--$2.50$, and slowly decreases as $J_2$ increases. Deep in the antiferromagnetic (AFM) phase, at large $J_2$ and large $\alpha$, the SRE is small, which is consistent with a ground state close to a N\'eel product state. The region of low SRE moves to larger $J_2$ as $\alpha$ decreases, in agreement with the $\alpha$-dependent threshold for the AFM phase. 

We next investigate how much of this information is retained by the SRE of two-site reduced density matrices. The reduced density matrix of sites $i$ and $j$ is obtained by tracing out all the remaining sites from the ground-state density matrix, and is given by
\begin{equation}
\rho_{ij}=\mathrm{Tr}_{\overline{ij}}|\psi_0\rangle\langle\psi_0|,
\end{equation}
where $|\psi_0\rangle$ denotes the ground state and $\overline{ij}$ represents the complement of the two-site subsystem, i.e., all sites except $i$ and $j$. In the Pauli basis, it can be written as
\begin{align}
\rho_{ij}=\frac14\sum_{a,b\in\{I,x,y,z\}}\langle\sigma^a_i\sigma^b_j\rangle\,\sigma^a\otimes\sigma^b,
\end{align}
 where $\sigma^I$ means just the identity matrix $I$. The U(1) symmetry of the XXZ Hamiltonian, together with the vanishing one-site expectation values, leaves only two independent correlators, $c_1=\langle\sigma^x_i\sigma^x_j\rangle=\langle\sigma^y_i\sigma^y_j\rangle$ and $c_2=\langle\sigma^z_i\sigma^z_j\rangle$. These correlators depend on $i$, $j$, $\alpha$, and $J_2$. Consequently, the two-site reduced density matrix takes the Bell-diagonal form
\begin{align}
\rho_{ij}=\frac{1}{4}\Big[I\otimes I+c_1\big(\sigma^x\otimes\sigma^x+\sigma^y\otimes\sigma^y\big)+c_2\,\sigma^z\otimes\sigma^z\Big].
\end{align}

This form allows us to calculate the SRE of the reduced state analytically. Only four of the $4^2=16$ Pauli expectation values  are nonzero. Consequently, the first term in Eq.~\eqref{eqn:mixed_SRE} becomes $-\log_2\!\big[\frac14(1+2c_1^4+c_2^4)\big]$, while the purity entering the correction term is $\mathrm{Tr}(\rho_{ij}^2)=\frac14(1+2c_1^2+c_2^2)$. Combining these contributions, we obtain the following expression of two-site SRE, 
\begin{align}
\mathcal{M}_2^{(2)}(\rho_{ij})=\log_2\left[\frac{1+2c_1^2+c_2^2}{1+2c_1^4+c_2^4}\right].
\end{align}

\begin{figure*}
 \centering
\includegraphics[width=0.75\linewidth]{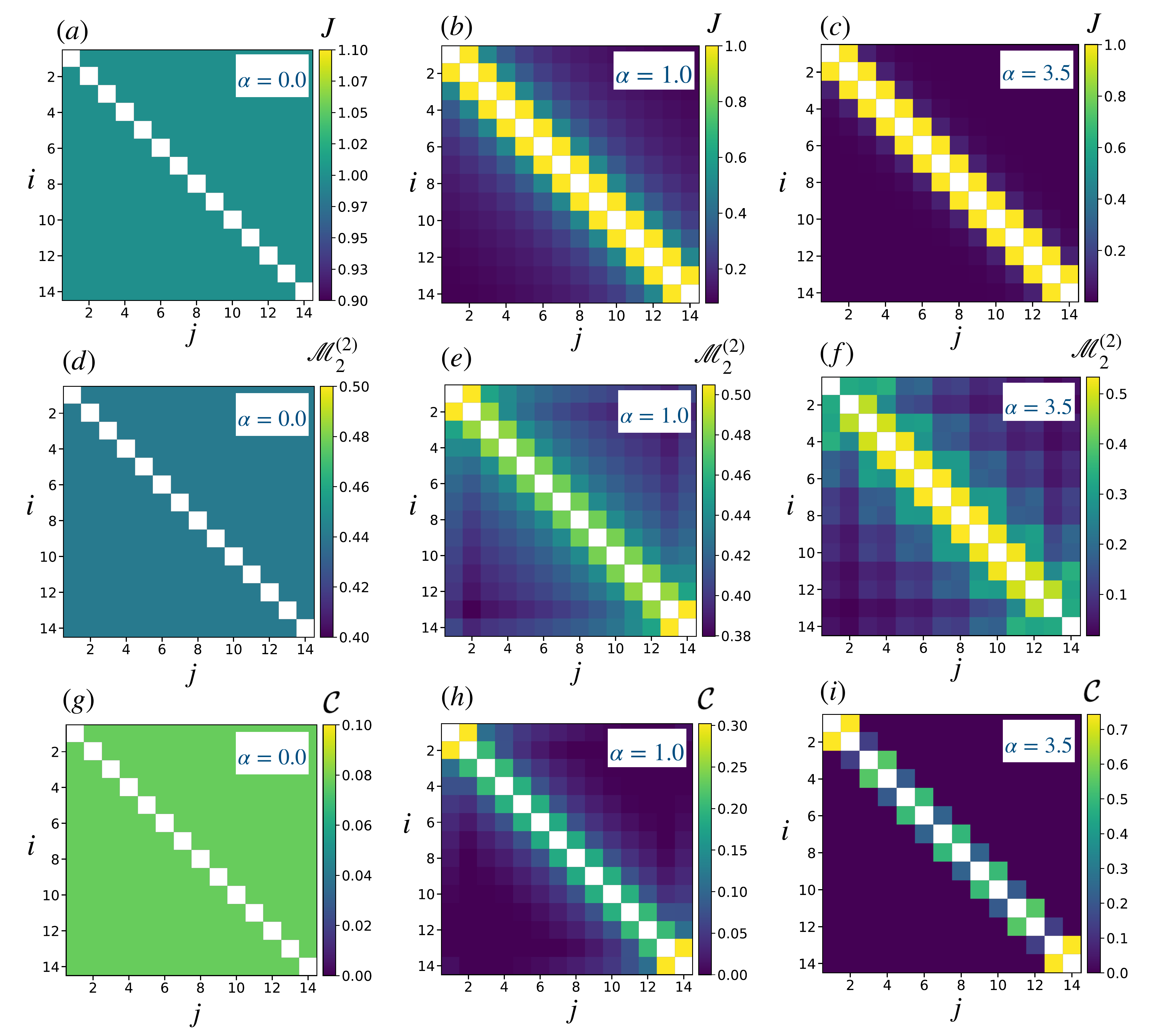}
\caption{{\bf Coupling strengths, nonstabilizerness, and pairwise entanglement in the ground state of the long-range XXZ model for $L=14$ and $J_2=0.5$}.  (a)--(c) show the coupling matrix $1/|i-j|^\alpha$ for $\alpha=0$, $1$, and $3.5$, respectively. (d)--(f) show the SRE of the two-qubit reduced state $\rho_{ij}$, while panels (g)--(i) show the corresponding concurrence.}
\label{fig:matrix}
\end{figure*}

 The two-site SRE, $\mathcal{M}_2^{(2)}$, as shown in Fig.~\ref{fig:SRE_static_phase_diagram}(b) retains several important features of the full-state SRE. In particular, it reproduces the zero-SRE region in the ferromagnetic (FM) phase and the sharp increase at $J_2=-1$. It also captures the dependence on both $\alpha$ and $J_2$, although its maximum value, $\mathcal{M}_2^{(2)}\approx 0.50$, is considerably smaller than that of the full state. This difference reflects the fact that the two-site reduced density matrix contains only information retained in the correlations between the selected pair of spins, whereas the full-state SRE also accounts for nonstabilizerness associated with correlations involving the rest of the system. In the FM phase, the vanishing two-site SRE is consistent with the stabilizer nature of the spin-polarized ground state. Near $J_2=-1$, the rapid variation of the two-site correlators $c_1$ and $c_2$ leads to a sharp increase in $\mathcal{M}_2^{(2)}$. In the AFM region, the reduced-state SRE becomes small, consistent with the ground state approaching a N\'eel-like product state. Thus, despite its smaller magnitude, the two-site SRE captures the main phase-dependent features of the full-state result, suggesting that two-site correlations provide a useful indicator of changes in nonstabilizerness across the phase diagram.

For completeness, we also show the half-chain entanglement entropy across the different phases of the model in Fig.~\ref{fig:SRE_static_phase_diagram}(c). A comparison with the SRE reveals that the CSB phase supports both substantial bipartite entanglement and a high degree of nonstabilizerness. In contrast, both quantities become zero in the FM phase, consistent with its product-state nature. This comparison highlights that the CSB phase is particularly rich in quantum resources, exhibiting both strong entanglement and pronounced nonstabilizerness. It also demonstrates the complementary role of these two measures in characterizing the different phases of the model.

\begin{figure*}
 \centering
\includegraphics[width=0.75\linewidth]{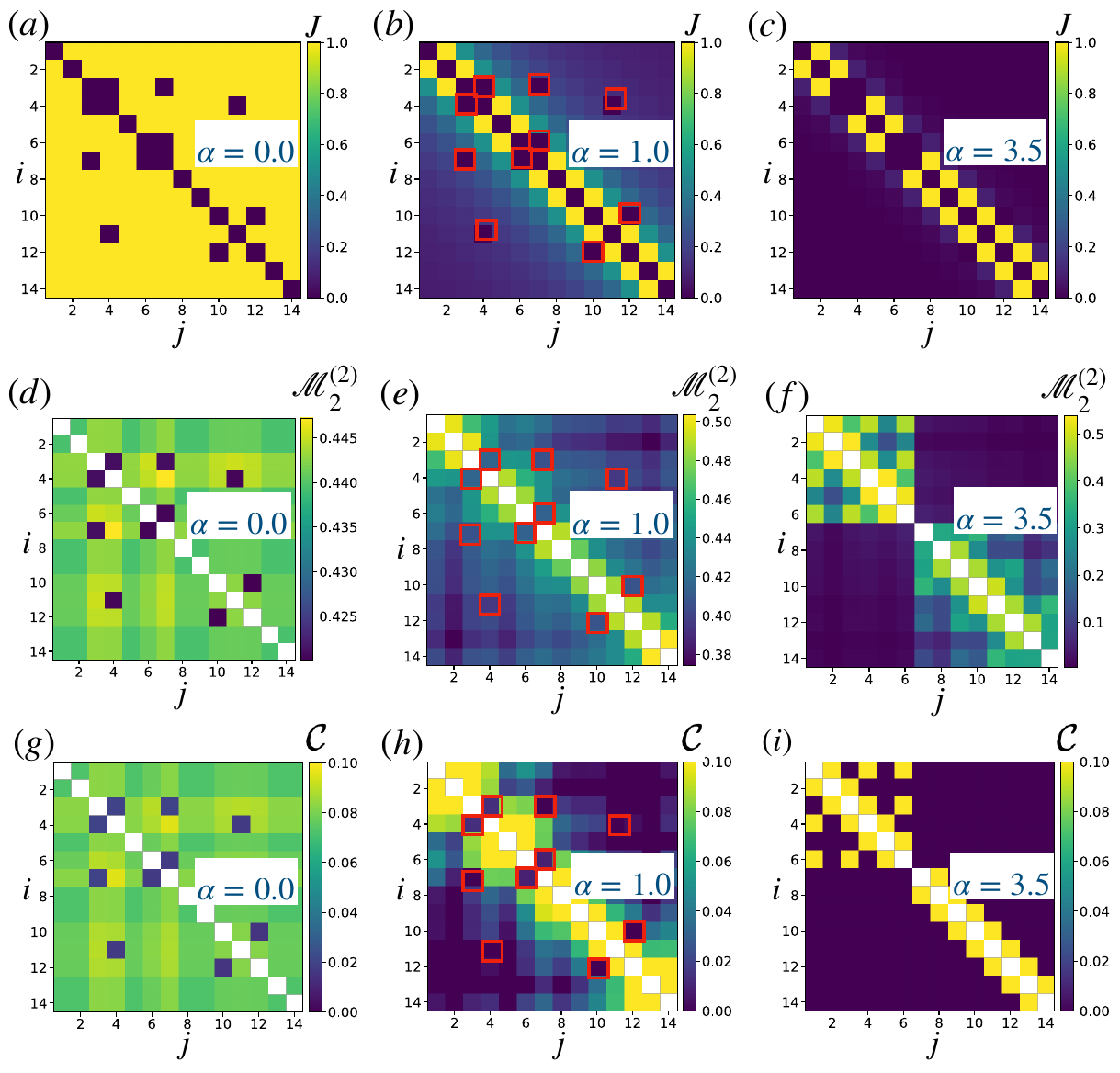}
\caption{{\bf Effect of broken couplings on the nonstabilizerness, and pairwise entanglement in the ground state of the long-range XXZ model}. Here all considerations are same as Fig.~\ref{fig:matrix} except  the links $(3,4)$, $(3,7)$, $(6,7)$, $(4,11)$, and $(10,12)$ are removed. (a)–(c) show the modified coupling matrix for $\alpha=0$, $1$, and $3.5$, respectively. (d)–(f) show the stabilizer Rényi entropy (SRE) of the two-qubit reduced state $\rho_{ij}$, while (g)–(i) show the corresponding concurrence. For convenience, the entries corresponding to the removed links at $\alpha=1.0$ are highlighted by red boxes.}
\label{fig:matrix_defect}
\end{figure*}

\subsection{Emergent Geometry of Quantum Correlations}
\label{results1}
Having established that the SRE of a small subsystem retains important features of the ground-state phase diagram, we next investigate how nonstabilizerness and entanglement are distributed across the chain, particularly beyond non-nearest neighbor sites. Although the previous analysis characterizes the overall amount of nonstabilizerness, it does not reveal how these quantum properties are shared between different pairs of spins. To address this, we construct a pairwise representation of quantum correlations by evaluating the SRE and the concurrence of the reduced state of two-qubits $\rho_{ij}$ for every pair of sites $(i,j)$. This allows us to compare the spatial distribution of nonstabilizerness and entanglement with the interaction profile imposed by the Hamiltonian. In this representation, the sites form the nodes of a network, while the corresponding two-qubit quantities characterize the quantum correlations associated with each pair. We refer to the resulting spatial patterns (adjacency matrix)  as an emergent geometry of quantum correlations.

We fix $J_2=0.5$ and consider three interaction ranges: $\alpha=0$, where all pairs interact with the same strength; $\alpha=1$, where the interactions decay slowly with distance; and $\alpha=3.5$, where the interactions decay rapidly and effectively become short-ranged. Figure~\ref{fig:matrix} compares the interaction matrix $J_{ij}=1/|i-j|^\alpha$ [\ref{fig:matrix}(a)-(c)] with the pairwise SRE [\ref{fig:matrix}(d)-(f)], and concurrence [\ref{fig:matrix}(g)-(i)]. This comparison allows us to examine whether the spatial organization of quantum resources follows the underlying interaction network and, importantly, whether nonstabilizerness and entanglement exhibit the same patterns.

For $\alpha=0$, the interaction matrix is uniform [Fig.~\ref{fig:matrix}(a)], and both the SRE and the concurrence are  uniform across all pairs [Fig.~\ref{fig:matrix}(d),(g)]. The SRE is approximately $\mathcal{M}^{(2)}_2\approx0.44$ (where, $\max(\mathcal{M}^{(2)}_2)\approx 0.58)$, while the concurrence remains small, with $\mathcal{C}\approx0.08$ (where, $\max({\mathcal{C}})=1)$. Thus, although all pairs have equal interaction strength, the pairwise entanglement remains weak. This is consistent with the fact that a spin cannot be strongly entangled with every other spin simultaneously, following the monogamy constraints.
For $\alpha=1$, the spatial patterns of nonstabilizerness and entanglement become markedly different. The SRE is largest for neighboring sites, reaching approximately $0.50$, and decreases gradually with distance, remaining above about $0.38$ even for distant pairs [Fig.~\ref{fig:matrix}(e)]. In contrast, the concurrence reaches a maximum of about $0.30$ and becomes negligible beyond a few lattice sites [Fig.~\ref{fig:matrix}(h)]. This difference indicates that pairwise nonstabilizerness can remain appreciable over distances where pairwise entanglement is weak or vanishes.
For $\alpha=3.5$, both quantities become more strongly concentrated near the diagonal, reflecting the predominantly short-range character of the interactions. The concurrence is largest for neighboring spins and rapidly decreases for more distant pairs [Fig.~\ref{fig:matrix}(i)]. The SRE also decreases with distance, but its spatial profile extends beyond the strongest interaction links and is less sharply localized [Fig.~\ref{fig:matrix}(f)]. For $\alpha=1$ and $3.5$, difference in the upper (or lower) diagonal values near the ends of the chain may also reflect the open boundary conditions and the reduced number of neighboring sites.

Overall, these results show that the spatial distribution of nonstabilizerness is not simply a copy of either the interaction profile or the pairwise entanglement network. In particular, the SRE reveals pairwise structure over distances where concurrence is strongly suppressed. This provides a finer-grained view of the ground state than a single global measure and suggests a useful way to identify which pairs of sites carry appreciable quantum resources. Such information may also help guide the design of quantum circuits by identifying important pairs for entangling operations and highlighting where long-range gates may be useful.

\subsection*{Sensitivity to missing couplings}

We next investigate how sensitively pairwise entanglement and nonstabilizerness respond to missing couplings in the interaction network. This provides a useful test of whether these quantities can serve as fingerprints for identifying defects in the underlying Hamiltonian. To this end, we remove five links, $(3,4)$, $(3,7)$, $(6,7)$, $(4,11)$, and $(10,12)$, while keeping all other parameters unchanged. The resulting SRE and concurrence maps are shown in Fig.~\ref{fig:matrix_defect} for three different interaction ranges, $\alpha=0$, $1$, and $3.5$.

For $\alpha=0$, all intact couplings have equal strength, and the SRE and concurrence maps exhibit an otherwise nearly uniform background. The removed links appear as distinct reductions in both quantities, making the defects readily identifiable. Thus, in this limit, both measures provide clear signatures of the missing interactions.

For $\alpha=1$, the defect signatures become less pronounced, particularly for the removed long-range links. For convenience, here we have highlighted the entries corresponding to the removed links   by red boxes. The nearest-neighbor defects remain relatively easier to distinguish, whereas the missing long-range couplings are less clearly resolved against the background of already weaker correlations. This is particularly relevant for concurrence, which can be small even for intact pairs separated by larger distances.

For $\alpha=3.5$, the spatial distribution of the two quantities reflects the predominantly short-range nature of the interactions. The concurrence map clearly reveals the missing nearest-neighbor links $(3,4)$ and $(6,7)$ through the suppression of pairwise entanglement at these positions. However, the visibility of these defects is not identical: the removal of $(6,7)$ produces a more prominent separation between the two groups of sites, whereas the signature of $(3,4)$ is embedded within the correlation pattern of the upper-left block. The SRE map, in contrast, exhibits a broader spatial distribution within the two blocks, while correlations across the two parts are strongly suppressed. This highlights the different responses of the two measures to the same set of defects.

\begin{figure}[htbp]
\centering
\includegraphics[width=0.8\linewidth]{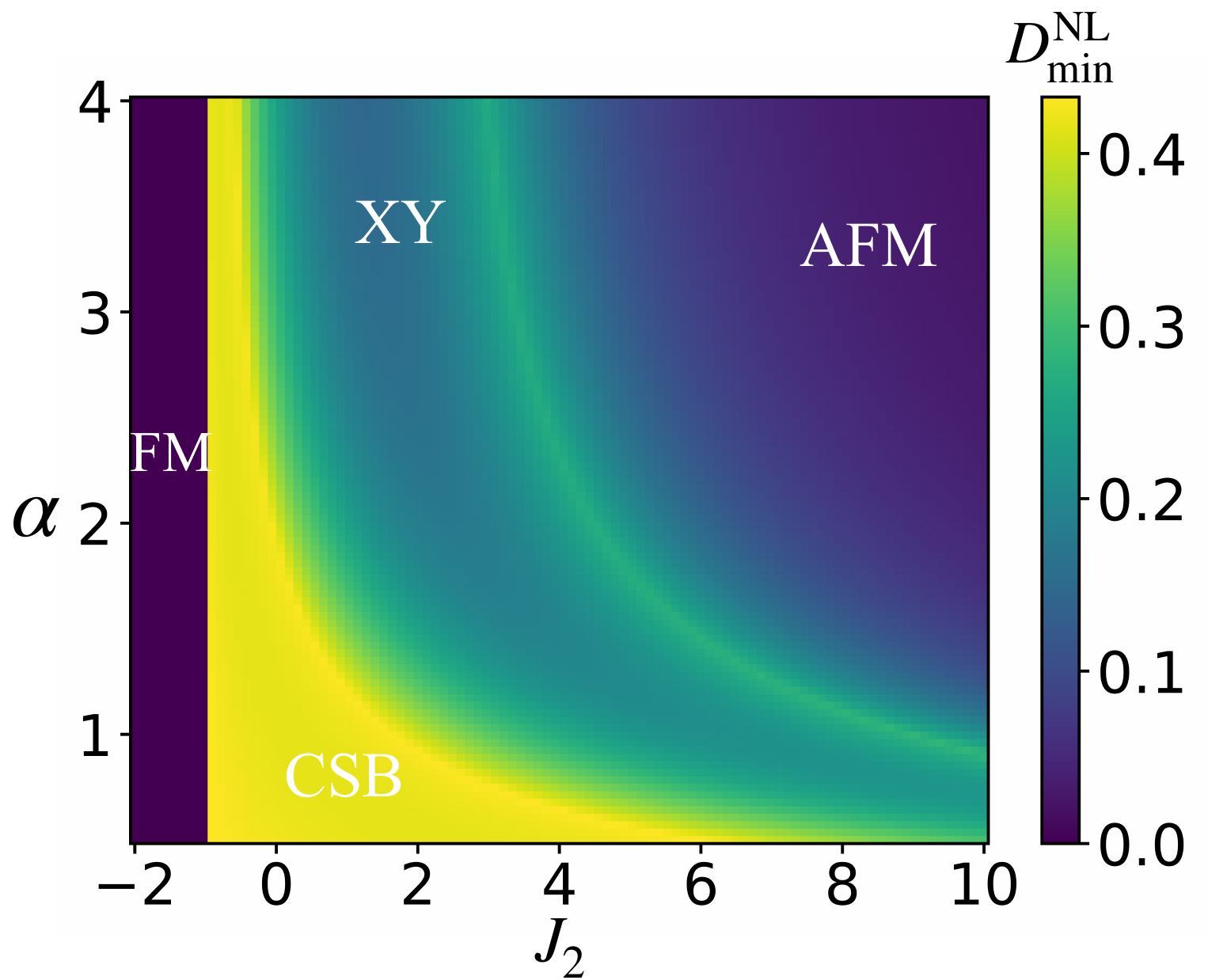}
\caption{{\bf Nonlocal magic of the ground state in the $(\alpha,J_2)$ plane}. Here we calculate NLM using the nonlocal min-relative entropy for a  2 : rest bipartition,  for $L=10$.}
\label{fig:nlmagic}
\end{figure}

These results show that missing couplings can reshape the spatial distribution of quantum correlations, with effects that depend on the interaction range. For the high $\alpha$ region, the removal of links can even generate an appreciable SRE and concurrence between pairs that previously exhibited little or no correlation. Thus, defects can reorganize—not merely suppress—quantum correlations, with SRE and concurrence providing complementary perspectives on this response.

\begin{figure*}[htbp]
\centering
\includegraphics[width=\linewidth]{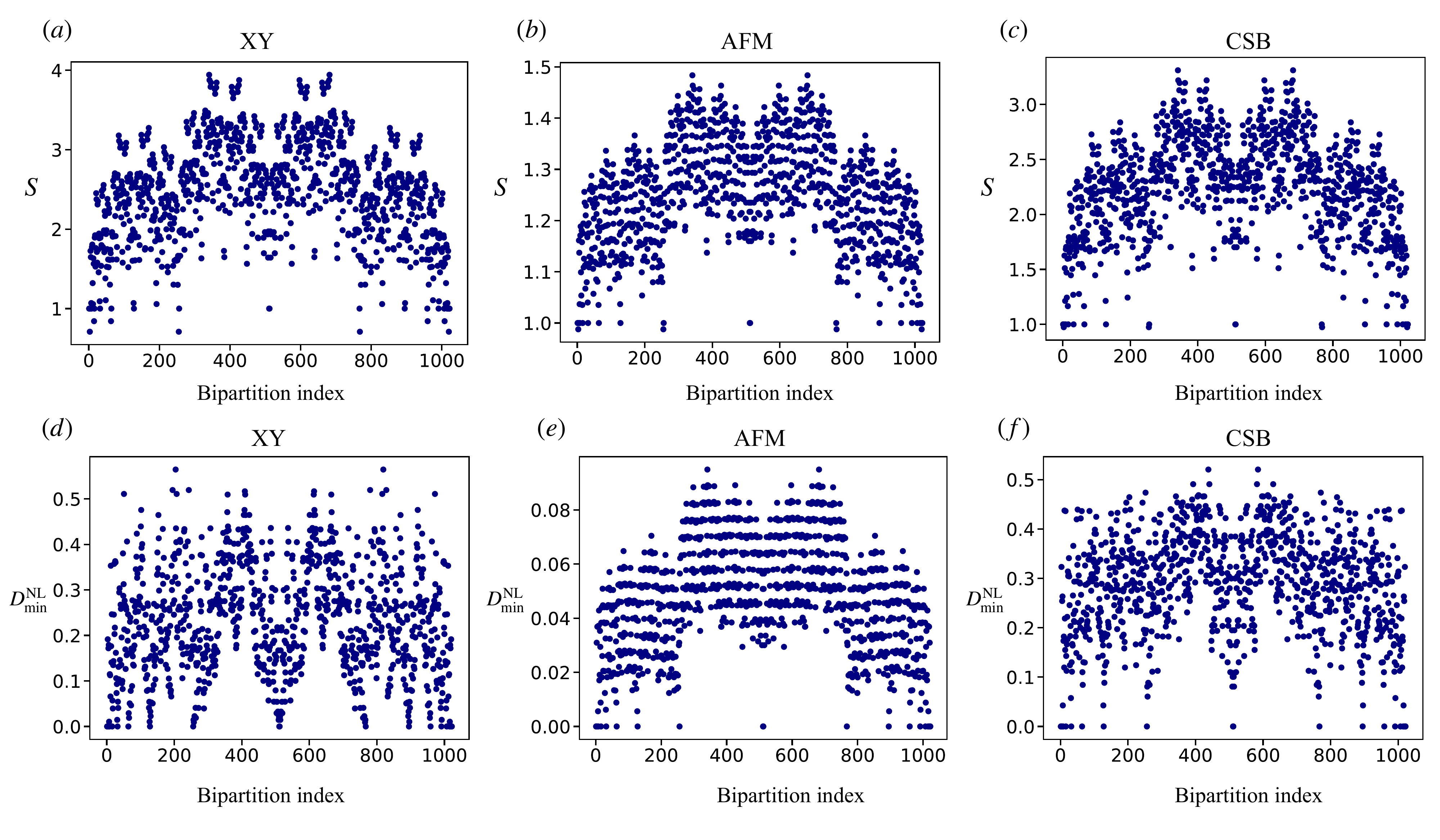}
\caption{{\bf Bipartite entanglement and nonlocal magic of the ground state of $H_{\rm LR\text{-}XXZ}$  for all $2^{L-1}-1$ bipartitions}. (a)–(c) presents Von Neumann entropy $S$.  (d)–(f) shows the behavior obtained for the nonlocal magic $D^{\mathrm{NL}}_{\mathrm{min}}$. The three columns correspond to the XY, AFM, and CSB regimes, respectively. Each point represents a bipartition $A|B$, labelled by an integer whose binary representation specifies the sites belonging to $A$. Here, we consider $L=10$.}
\label{fig:nlmagic_bipart}
\end{figure*}

\subsection{Nonlocal Magic generation in long-range XXZ}
\label{results2}
So far, we have examined the generation and distribution of magic at the level of the full system and its reduced subsystems, including individual pairs of spins. However, these analyzes do not reveal how much of the magic is genuinely nonlocal, arising from correlations shared between different parts of the system. This question is particularly relevant in the presence of long-range interactions, where quantum correlations can extend across large distances. As mentioned in Sec.~\ref{measures}, a stricter notion of nonstabilizerness is obtained by relaxing the restriction to local unitary operations, including non-Clifford gates. If nonstabilizerness persists under such operations, it can be identified as nonlocal magic. In this work, we also investigate whether the magic generated in the quantum system has a genuine nonlocal component. To this end, we calculate the nonlocal magic in the ground state using the nonlocal min-relative entropy (NMRE)~\cite{Sierant_2026}.

We consider following bipartition of the chain $1\,2: 3\, 4\, \dots \, L$, and evaluate the nonlocal magic across this cut.  Unlike the full-state and reduced-state SREs, this measure is designed to capture the nonlocal component of magic shared between the two halves. We calculate NMRE throughout the \((\alpha,J_2)\) plane to examine how it  varies across the different phases. The resulting phase diagram is shown in  Fig.~\ref{fig:nlmagic}.

\begin{figure*}[htbp]
    \centering
    \includegraphics[width= \linewidth]{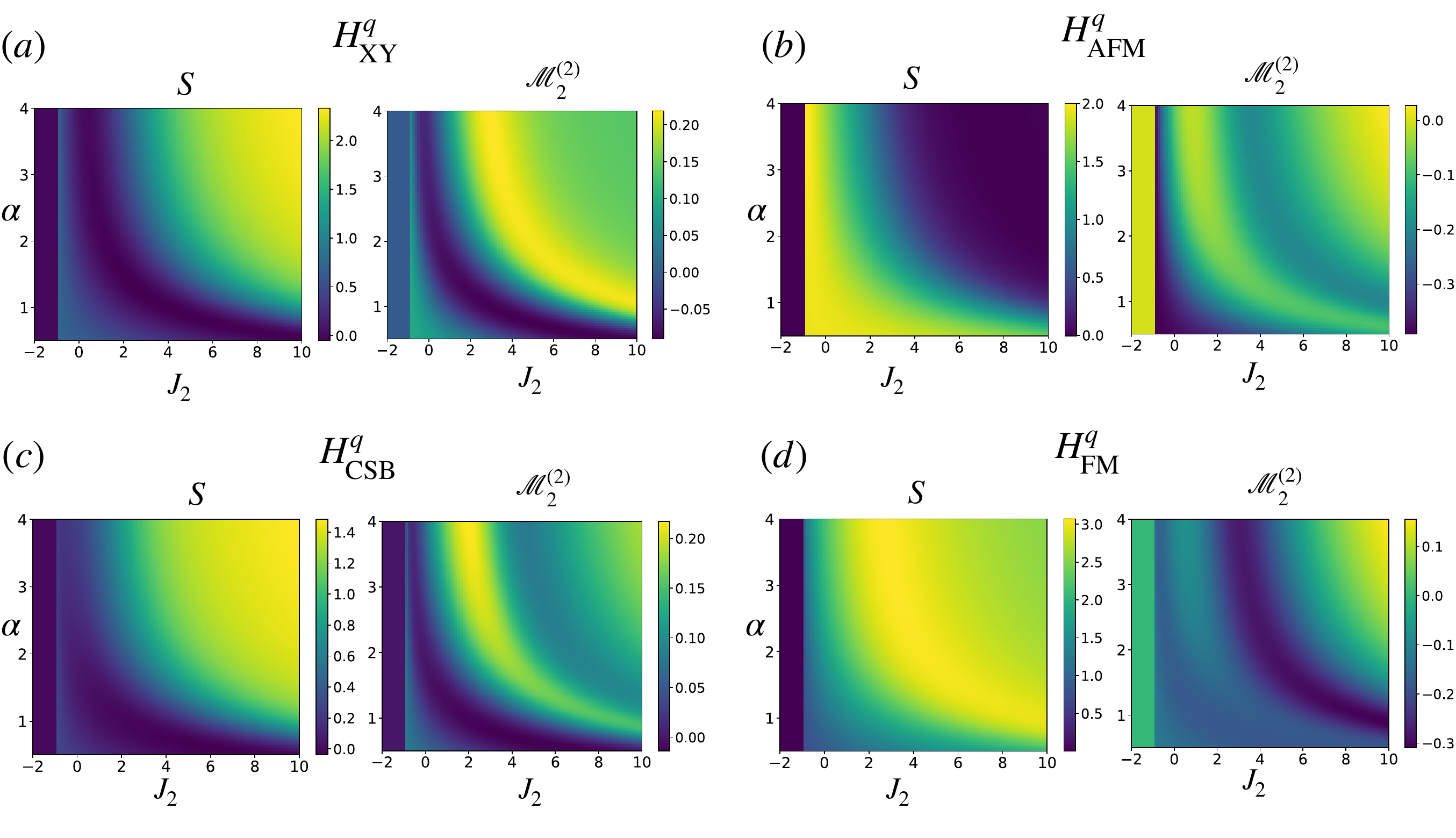}
    \caption{{\bf Dynamical gains in entanglement entropy and nonstabilizerness following global quantum quenches.} 
The color maps show the changes in (left) half-chain entanglement entropy, $\Delta S$ (Eq.~\ref{eq:ee_gain}), and (right) two-qubit stabilizer Rényi entropy, $\Delta\mathcal{M}_2^{(2)}$ (Eq.~\ref{eq:sre_gain}), as functions of the initial Hamiltonian parameters $(\alpha,J_2)$, following quenches to (a) $H_{\mathrm{XY}}^q$, (b) $H_{\mathrm{AFM}}^q$, (c) $H_{\mathrm{CSB}}^q$, and (d) $H_{\mathrm{FM}}^q$. The results highlight the distinct dynamical responses of entanglement and nonstabilizerness: regions of positive entanglement gain can coexist with negative SRE gain, indicating that enhanced entanglement does not necessarily imply enhanced nonstabilizerness. Here, the results are presented for $L=10$.}
    \label{fig:EE_SRE_quench}
\end{figure*}

Interestingly, comparing this phase diagram with the magic phase diagram obtained using  Eqs.~(\ref{eqn:pure_SRE}) and ~(\ref{eqn:mixed_SRE}), as shown in Fig.~\ref{fig:SRE_static_phase_diagram}(a)-(b), we find that the overall phase structure remains almost unchanged, although some transition lines are more prominent in the nonlocal magic. However, a point-by-point comparison should be made with care, since the two measures are defined differently and capture different aspects of magic. Nevertheless, we argue that the magic generated in this system has a nonlocal component, with long-range interactions playing an important role. In particular, the CSB phase and the low-$\alpha$ region exhibit high nonlocal magic over a wide range of $J_2$.

For completeness, we provide more detailed information by analyzing the dependence of the entanglement entropy [Figs.~\ref{fig:nlmagic_bipart}(a)-(c)] and NMRE [Figs.~\ref{fig:nlmagic_bipart}(d)-(f)] on the choice of bipartition for the three phases of the model. The bipartition index labels the different ways of dividing the chain into two subsystems. In all three phases, the entanglement entropy exhibits a clear dependence on the bipartition, with a broadly symmetric profile and a higher values around the central region of the index range. However, the detailed variation differs across the phases. In the XY and CSB phases, the entropy spans a relatively broad range of values, whereas in the AFM phase it remains within a considerably narrower range.

The NMRE exhibits a markedly different dependence on the bipartition. In the XY phase [Fig.~\ref{fig:nlmagic_bipart}(d)], it shows strong fluctuations, with values spread over a broad range and several pronounced low-value regions. A similarly broad distribution is observed in the CSB phase [Fig.~\ref{fig:nlmagic_bipart}(f)], although the values are generally more concentrated around $D_{\min}^{\mathrm{NL}}\sim 0.20$--$0.40$. In contrast, the AFM phase [Fig.~\ref{fig:nlmagic_bipart}(e)] displays a more structured dependence: the NMRE forms distinct bands of values, with higher values in the central part of the bipartition-index range and a clear reduction towards the outer regions. Thus, even within a given phase, different bipartitions can yield substantially different amounts of nonlocal magic.


\subsection{Quantum Quench Dynamics}
\label{quench}

We now turn to the nonequilibrium dynamics of nonstabilizerness and entanglement following global quantum quenches. In particular, we ask whether the generation of magic follows the same trends as entanglement growth when a system is driven out of its ground state. To address this question, we consider four time-independent quench Hamiltonians, each corresponding to a different phase of the long-range XXZ model:
\begin{align}
H^q_{\mathrm{XY}} &= H(\alpha=3.5,J_2=0.5), \nonumber\\
H^q_{\mathrm{AFM}} &= H(\alpha=3.5,J_2=9), \nonumber\\
H^q_{\mathrm{CSB}} &= H(\alpha=1,J_2=3), \nonumber\\
H^q_{\mathrm{FM}} &= H(\alpha=2,J_2=-1.5).
\end{align}
 For each quench, we prepare the ground state of the Hamiltonian $H(\alpha,J_2)$ as initial state and time evolve it under one of the four fixed quench Hamiltonians. By varying the parameters $(\alpha,J_2)$, we get different initial states which we evolve under the four Hamiltonians. We examine how the dynamical response depends on both the initial state and the phase associated with the quenching Hamiltonian.

To quantify the changes induced by the quench, we consider the gains in SRE and entanglement entropy, defined as
\begin{align}
\Delta\mathcal{M}_2^{(2)}(t)
&=\mathcal{M}_2^{(2)}(t)-\mathcal{M}_2^{(2)}(0),
\label{eq:ee_gain}\\
\Delta S(t)&=S(t)-S(0),
\label{eq:sre_gain}
\end{align}
where $\mathcal{M}_2^{(2)}$ is the SRE of a two-qubit reduced state and $S$ is the von Neumann entropy of a half-chain, and $\mathcal{M}_2^{(2)}(t)$ $(S(t))$ is the average 2-site SRE (half-chain entanglement entropy) of the time evolving state between time $t=10$ to $t=15$. Thus, the two quantities characterize the change in nonstabilizerness and bipartite entanglement, respectively, following the same quench protocol.

Figure~\ref{fig:EE_SRE_quench} shows the gain in two-qubit SRE over the $(\alpha,J_2)$ plane for the four quench Hamiltonians. The response is strongly dependent on the choice of the quench Hamiltonian and the initial state. The XY and CSB quenches exhibit more extensive regions of positive SRE gain, although both also contain regions of negative gain, indicating that the evolution can either enhance or reduce the nonstabilizerness retained in a two-qubit subsystem. In contrast, the AFM quench leads to a decrease in SRE over a substantial part of the parameter plane. The FM quench also produces an extended region of negative SRE gain, but positive gains occur for other initial parameters. These results show that a global quench does not necessarily enhance nonstabilizerness: its response depends on the relation between the initial state and the Hamiltonian governing the subsequent evolution.

We next compare these results with the corresponding gain in half-chain entanglement entropy, shown in Fig.~\ref{fig:EE_SRE_quench}. The entanglement response exhibits a markedly different pattern. The XY and CSB quenches generally produce larger entropy gains towards high $J_2$ and high $\alpha$, whereas the AFM quench shows its largest gains at lower values of $J_2$. The FM quench, in contrast, enhances the half-chain entanglement over a broad region of the initial parameter plane.

A comparison of Figs.~\ref{fig:EE_SRE_quench}(a)-(d) reveals that the regions of positive SRE and entanglement gains do not generally coincide. In particular, there are regions where the half-chain entanglement increases while the two-qubit SRE decreases. This contrasting response is especially important: the generation of entanglement does not necessarily imply an increase in nonstabilizerness. The two quantities therefore capture different aspects of the evolving many-body state. 

\begin{figure}[htbp]
    \centering
    \includegraphics[width=0.85\linewidth]{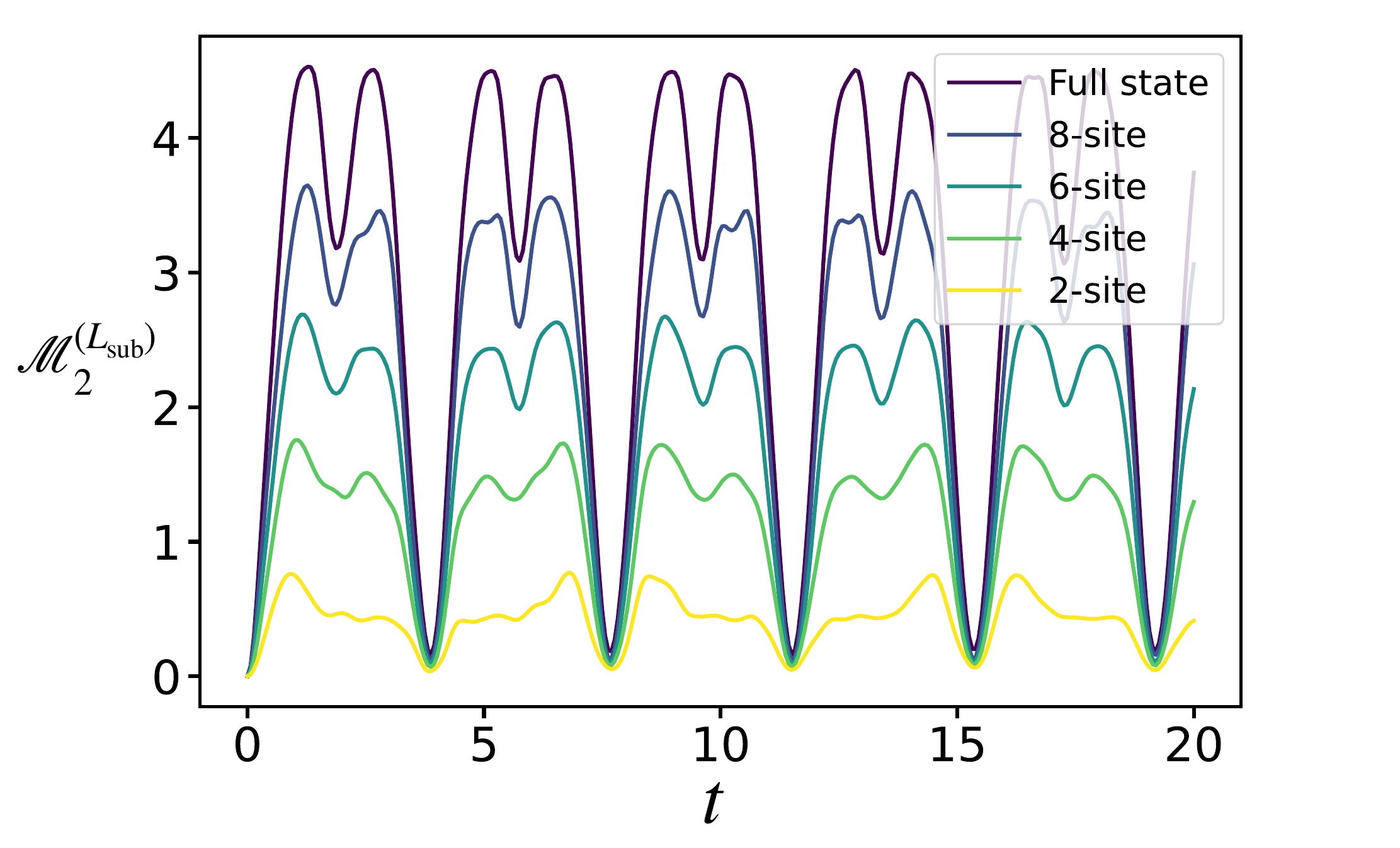}
\caption{{\bf Time evolution of the SRE for the full state and different subsystem sizes.} Here, we consider a system of size $L=10$ and subsystem sizes $L_{\mathrm{sub}}=2,4,6,8$. We plot the subsystem SRE $\mathcal{M}_2^{(L_{\mathrm{sub}})}$ following a global quantum quench in CSB phase, with $J_1=-1$, $J_2=-0.5$, and $\alpha=1.1$. The agreement with the full-state dynamics improves systematically with increasing subsystem size.}
    \label{fig:quench_subsystem}
\end{figure}

 In Fig.~\ref{fig:quench_subsystem}, we further examine how the dynamical SRE depends on the subsystem size. The figure shows the time evolution of the SRE for different subsystem sizes ($L_{\mathrm{sub}}=2,4,6,8$), along with that of the full state. We find that the SRE increases with subsystem size, and the dynamics of larger subsystems follow the full-state behavior more closely. In particular, the 8-site subsystem captures the temporal evolution better than the smaller subsystems. Nevertheless, the two-site subsystem already captures the main features of the dynamics, while larger subsystems provide a more complete picture, with their SRE values gradually approaching those of the entire system.

Taken together, these results demonstrate that the dynamical generation of entanglement and nonstabilizerness are not interchangeable processes. Their responses depend differently on the initial state and the post-quench Hamiltonian, and can even have opposite signs under the same evolution. This highlights the importance of tracking magic independently of entanglement when characterizing nonequilibrium quantum dynamics.

\section{Discussion}
\label{conclusion}

In this work, we have investigated the ground-state and nonequilibrium properties of quantum magic in a one-dimensional long-range XXZ model, with particular emphasis on its partial accessibility, spatial distribution, and nonlocal character. By comparing different measures of nonstabilizerness with entanglement-based diagnostics, we have shown that magic provides information about the quantum state that is not always captured by entanglement alone.
Our ground-state analysis first demonstrates that the full-system SRE exhibits a clear dependence on the parameters of the model and reflects the different magnetic phases. Importantly, several of these phase-dependent features are retained by the SRE of a two-qubit reduced state.  This suggests that useful information about nonstabilizerness can remain accessible even when measurements are restricted to a small subsystem.

We further explored the spatial organization of quantum correlations by constructing pairwise maps of SRE and concurrence. The two quantities exhibit different spatial profiles, particularly when the interactions extend over longer distances. While concurrence becomes strongly suppressed for sufficiently distant pairs, the pairwise SRE can remain appreciable. Thus, nonstabilizerness in reduced states is not simply a proxy for pairwise entanglement. Our analysis of missing couplings further shows that both measures respond to defects in the interaction network, although their sensitivity depends on the interaction range and the underlying correlation structure. In this respect, their combined spatial patterns provide complementary information about the interaction network and may be useful in Hamiltonian-learning protocols.

Beyond the pairwise description, we have investigated the nonlocal component of magic using the nonlocal min-relative entropy. The phase diagram reveals a substantial nonlocal contribution to magic, particularly in the CSB phase and in the low-$\alpha$ regime. We have also shown that the NMRE depends strongly on the choice of bipartition. This dependence is more structured and fluctuating than that of the entanglement entropy, especially in the XY and CSB regimes. Consequently, the amount of nonlocal magic cannot be inferred directly from the entanglement entropy or from a single bipartition. The choice of partition itself plays an important role in revealing how magic is distributed across the many-body state.

Finally, our quench analysis highlights the distinct dynamical responses of entanglement and nonstabilizerness. Depending on the initial state and the quench Hamiltonian, the two-qubit SRE can either increase or decrease, even in regions where the half-chain entanglement entropy grows. In particular, the two quantities can exhibit opposite responses under the same quench. This provides further evidence that entanglement growth alone is insufficient to characterize the generation of quantum resources beyond the stabilizer framework.

 \section{Acknowledgment}

S.S.R. acknowledges support from the Faculty Research Scheme at IIT (ISM) Dhanbad, India, under Project No. FRS/2024/PHYSICS/MISC0110, and from the Anusandhan National Research Foundation (ANRF), Government of India, under Grant Nos. ANRF/ARG/2025/004617/PS and ANRF/ECRG/2025/002793/PMS.  A.B. acknowledges support from ANRF under Grant No. ANRF/ARG/2025/004617/PS, the National Board for Higher Mathematics (NBHM), Department of Atomic Energy (DAE), Government of India, under Grant No. 02011/32/2025/NBHM(R.P)/R\&D II/9677, and the Seed Money Scheme of Birla Institute of Technology Mesra under Grant No. DRIE/SMS/DRIE-10917/2025-26/3857.

\appendix
\newpage
\bibliography{references}{}

\end{document}